%% file: main.tex
\documentclass[10pt,twocolumn]{article}
\usepackage[letterpaper,top=.62in,bottom=.62in,left=.74in,right=.74in]{geometry}
\usepackage{amsmath,amssymb,graphicx,booktabs}
\usepackage[T1]{fontenc}
\usepackage{lmodern}
\usepackage[hidelinks]{hyperref}
\newcommand{\AcceptTEE}{\mathsf{Accept}_{\mathrm{TEE}}}
\newcommand{\AcceptZK}{\mathsf{Accept}_{\mathrm{ZK}}}
\newcommand{\Verify}{\mathsf{Verify}}
\title{\bfseries Private and Verifiable Execution at the Edge:\\A Defense-in-Depth Architecture for Trusted Computing}
\author{\begin{tabular}{@{}c@{\hspace{2.2em}}c@{}}
Giovanni Mazzeo & Giovanni Maria Cristiano\\[3pt]
{\small University of Naples Parthenope} & {\small University of Naples Parthenope}\\
{\small Naples, Italy} & {\small Naples, Italy}\\[9pt]
Kyle Habib & Faisal Mehrban\\[3pt]
{\footnotesize \texttt{Kyle@habib.com}} & {\footnotesize \texttt{Faisal@mehrban.ai}}
\end{tabular}}
\date{}
\hypersetup{pdftitle={Private and Verifiable Execution at the Edge: A Defense-in-Depth Architecture for Trusted Computing},pdfauthor={Giovanni Mazzeo, Giovanni Maria Cristiano, Kyle Habib, Faisal Mehrban}}
\begin{document}
\raggedbottom
\twocolumn[
\begin{@twocolumnfalse}
\maketitle
\noindent{\small\textbf{Abstract---}}\begingroup\small 
As latency-sensitive computation moves closer to users, data sources, and autonomous decision-making systems, a central challenge is to preserve confidentiality and execution integrity without placing the full cost of independent verification on the critical path. Trusted Execution Environments (TEEs) offer hardware-enforced isolation and remote attestation, but depend on hardware and firmware trust assumptions and may be undermined by vendor-specific vulnerabilities, side channels, and physical compromise. We present a defense-in-depth architecture for private and verifiable execution on heterogeneous edge infrastructure. The design combines (i) multi-vendor diversity with rotating primary executors and asynchronous accountability, (ii) platform ownership assurance to constrain execution to approved deployment domains, and (iii) asynchronous zero-knowledge proofs as an independent correctness backstop for selected state transitions. It separates low-latency attested execution from higher-assurance verification, enabling irreversible actions to be gated on independently verified state. We formalize the threat model, analyze the guarantees and limitations of the mechanisms, and present the original financial-workload throughput evaluation alongside additional measurements of a stateful resource-authorization prototype on ordinary and Intel TDX confidential VMs. Median provisional policy computation is 0.408 and 0.618 ms, respectively, while proof generation takes 7.195 and 14.187 s; all 60 measured proofs verify independently against supplied development keys. The concurrent authorization benchmark completes 252,155 measured operations without response failures across both environments; independently verified hardware quotes bind the TDX measurement artifacts to external challenges. We describe how the architecture can support verifiable AI agents by protecting sensitive execution context and verifying explicitly specified action policies, without assuming that attestation or a proof establishes the semantic correctness of an AI decision.
\par\endgroup\vspace{0.65em}
\vspace{1em}
\end{@twocolumnfalse}
]
\section{Introduction}
Latency-sensitive applications increasingly execute computation closer to users, data sources, and decision-making systems. Examples include industrial monitoring, enterprise data processing, and autonomous AI agents that access private context and invoke external tools. Such workloads must reconcile low latency, confidentiality of inputs and intermediate state, integrity of computation, and independently checkable evidence that specified execution rules were followed. Outsourcing execution introduces trust in the operator and its software and hardware stack.

Trusted Execution Environments (TEEs) offer hardware-enforced isolation and remote attestation, allowing an external verifier to evaluate evidence about the measured software and its configuration. In conjunction with authenticated channels and secure application design, TEEs can protect sensitive data from privileged host software within platform-specific assumptions, and bind execution evidence to a measured implementation and authorized configuration.

However, TEEs should not be treated as an unconditional root of trust. Microarchitectural and speculative-execution side channels can undermine isolation \cite{foreshadow}, and physical attacks have demonstrated weaknesses in some confidential-computing deployments \cite{teefail}. Remote attestation also does not, by itself, establish platform ownership or physical deployment domain. Prior TEE-assisted distributed protocols and confidential computation systems demonstrate the utility of hardware isolation and attestation \cite{pol,rem,fastkitten,teerollup}; we explicitly consider compromise of that hardware trust.

We present a defense-in-depth design combining three mechanisms. First, heterogeneous TEE vendors and rotating primary executors reduce prolonged reliance on a single hardware stack. The primary executes immediately, while independent re-execution and challenges occur asynchronously. Second, platform ownership assurance (POA) supplements manufacturer attestation with evidence from an approved infrastructure owner, restricting the set of admissible execution platforms. Third, zero-knowledge (ZK) validity proofs provide an independent means of verifying selected state transitions, with proof-gated finalization when consequences are irreversible.

The design targets managed edge infrastructure: distributed confidential-computing nodes in approved deployment domains, closer to workloads where practical. It does not assume equivalent physical-security guarantees on arbitrary endpoint devices. The verification and audit layer can be implemented as an independently administered authenticated log.

Our contribution is an execution architecture that composes hardware diversity, deployment-domain assurance, and independent verification under a common state and action policy. We specify which evidence suffices for a provisional result and which is required for irreversible effects; analyze the guarantees under hardware compromise; and evaluate the provisional-computation and proof-gated paths on a stateful authorization workload. We further identify how this model can mediate AI agent actions without claiming to verify the semantic quality of AI-generated decisions.

\paragraph{Relation to prior work.} Ekiden and the Confidential Consortium Framework combine trusted execution with authenticated state and distributed trust \cite{ekiden,ccf}. TEERollup uses heterogeneous TEEs and challenge mechanisms to address compromised and unavailable executors \cite{teerollup}; Trusted Compute Units support composable verifiable computation across TEEs and zero-knowledge virtual machines \cite{tcu}. Optimistic TEE-Rollups combine hardware attestation with stochastic proof checks for AI inference \cite{otr}; our protected actions instead require proof coverage of the relevant state history. Proof of Cloud binds confidential-VM attestation to infrastructure provenance \cite{dcea}. Where Proof of Trusted Execution studies TEE-backed distributed agreement \cite{pote}, our design distinguishes admissibility of the executing platform, correctness of the committed transition, and authorization of its external effects. In particular, a valid attestation is insufficient to authorize an irreversible action if the execution hardware is compromised. The proposed composition and its threat analysis, rather than a new attestation or proof primitive, constitute the contribution.

\section{Architecture for Private and Verifiable Execution}
\begin{figure}[t]
\centering
\includegraphics[width=\columnwidth]{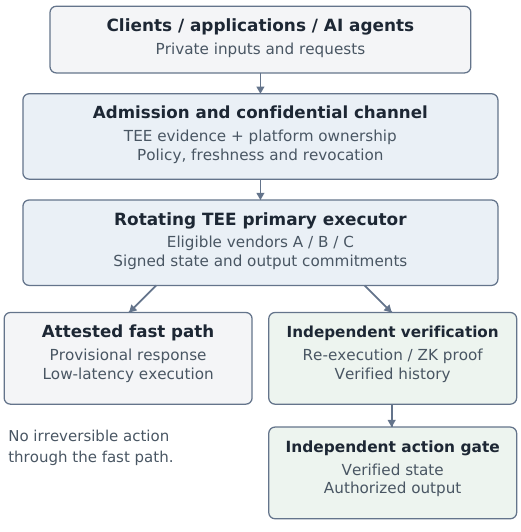}
\caption{Confidential execution, asynchronous verification, and policy-gated finalization. Access to private inputs and witnesses is controlled independently of public verification evidence.}
\label{fig:arch}
\end{figure}

Fig.~\ref{fig:arch} shows the high-level architecture. Clients submit authenticated requests containing data or references to data, a policy identifier, and a freshness or sequence identifier. An admission layer checks executor evidence against policy, including approved software measurements, vendor eligibility, deployment-domain membership, and revocation status. Where confidentiality is required, clients establish authenticated encrypted channels to keys bound to admitted execution environments before releasing sensitive inputs. Persistent storage encryption, secrets, and key distribution are governed by the applicable trust policy.

A primary TEE-backed executor processes an admitted request or batch, applies approved execution rules, and returns a signed result with a commitment to its inputs, policy, prior and resulting state, and output. The service can provide a low-latency response based on this evidence. Such a response is provisional with respect to independent correctness verification: an attested result is not necessarily correct if the underlying TEE is compromised.

A verification layer maintains authenticated policy versions, executor authorizations, commitments, and proof-verified checkpoints. It may use a distributed ledger or an independently controlled authenticated log and verifier. Its integrity and consistency are explicit safety assumptions, and its availability is required for progress. Policy changes must be authenticated by an authority independent of the potentially compromised execution operator; otherwise that operator could simply authorize a weakened policy. An authenticated serving layer distributes authorized outputs and verification evidence without putting all retrieval on the execution-critical path. External data (e.g., market feeds, sensor readings, tool responses) is authenticated and committed to the relevant epoch; verification establishes how supplied data was used, not its truth.

Two assurance levels are distinguished. The attested fast path checks that execution evidence meets configured TEE and deployment admission policies. The independent path verifies a specified correctness relation over committed state and inputs using a ZK proof. Clients may accept provisional results from the first level. Irreversible actions must be mediated by an independently enforced action or finalization gate requiring the second level; otherwise a compromised executor could bypass the intended check.

\subsection{Application to verifiable AI agents}
AI agents may process private user preferences, memory, business data, and limited-scope tool credentials while generating candidate actions. Recent work on agent identity, runtime attestation and cryptographically verifiable authorization motivates explicit action-policy binding \cite{ati,cva}. The architecture can protect that context within an admitted confidential environment and bind a proposed action to a measured agent runtime, policy version, and relevant state. A deterministic policy monitor can enforce caller authorization, permitted tools, resource limits, and other explicit constraints. Where the policy is encoded in a proof relation, an independent verifier can check that an action or state update conforms to those constraints before release. For example, an action gate could verify that a proposed tool call names an authorized recipient, complies with a resource limit, and has a fresh, single-use request identifier. The agent must not possess independent credentials or network authority that bypass the gate for protected actions.

Attestation identifies the measured runtime and configuration under platform assumptions; a validity proof demonstrates satisfaction of the encoded relation. Neither by itself establishes that an AI model's reasoning is true, safe, unbiased, or appropriate, nor that an external tool's response is accurate. Stochastic model outputs and external observations may be treated as committed inputs to the deterministic policy monitor unless their computation is included in the proved relation. We do not claim end-to-end proofs of arbitrary model inference or measured AI agent performance.

\section{Threat Model}
Critical computation runs in attested execution environments and produces signed commitments. The host OS, hypervisor, orchestration, storage, and network may be adversarial. The infrastructure or service operator is a potential adversary for integrity: it may deviate from approved rules, selectively censor requests, misrepresent results, or weaken admission policies. We do not assume the operator is unable to deny service.

A privileged host may schedule or interrupt execution, manipulate external I/O, attempt rollback or fork attacks against persistent state, or launch older software. A network adversary may observe metadata, delay, reorder, partition, and replay messages. These threats require authenticated channels, freshness and version checks, and an external state-continuity mechanism.

We additionally consider a vendor-compromise adversary exploiting the hardware, firmware, SDK, or attestation stack of a TEE vendor; a side-channel adversary observing implementation-dependent leakage; and a physical adversary with access to the platform. TEEs are not assumed tamper-proof; vendor diversity does not prevent all correlated vulnerabilities. Confidentiality may fail if a TEE protecting relevant plaintext or keys is compromised.

Adversarial goals include (i) unauthorized computation or acceptance of incorrect transitions; (ii) manipulation, censorship, or replay of requests; (iii) relocation or proxying while presenting valid-looking evidence; (iv) rollback, fork, or inconsistent state; (v) disclosure of data, sensitive state, or keys; and (vi) degradation of availability.

We assume standard cryptographic primitives behave as intended, verification policies are correctly implemented, and trust roots remain uncompromised as specified for each claim. For ZK verification we assume proof-system soundness and a correct implementation of the intended relation. Confidentiality additionally requires correct secure-channel establishment, key management, application isolation, and absence of effective attacks on every environment entrusted with plaintext. We do not claim availability against an operator controlling all infrastructure, general fairness, or secrecy of observable metadata.

\section{Mitigations for TEE Risks}
\subsection{Multi-vendor diversity and asynchronous accountability}
Multi-vendor diversity reduces prolonged reliance on a single TEE stack without requiring synchronous cross-vendor agreement for each execution epoch. For each epoch $t$ (a request, batch, or time window), one eligible executor acts as primary. It orders requests where applicable, executes an approved transition, and produces a commitment. Diversity is enforced across time and verification roles rather than by a synchronous per-epoch quorum.

Let $I_t$ denote the canonically encoded input batch, $P_t$ the execution rules and parameters, $S_t$ and $S_{t+1}$ the pre- and post-state, and $O_t$ the output. Their commitments are $r^I_t$, $r^P_t$, $r^S_t$, $r^S_{t+1}$, and $r^O_t$. The primary produces
\begin{equation}
 C_t=H\bigl(\operatorname{enc}(d,t,r^I_t,r^P_t,
 r^S_t,r^S_{t+1},r^O_t)\bigr),
 \label{eq:commit}
\end{equation}
where $d$ denotes the execution domain and $\operatorname{enc}$ is unambiguous and domain-separated. Commitments to private, low-entropy values must be hiding or suitably randomized; hashing predictable sensitive data alone does not establish confidentiality.

An attestation bundle $Q_t$ binds an execution signing key to the approved measurement, vendor, security version and configuration. A signed commitment binds the particular epoch and result to that key. The verifier accepts $C_t$ for the fast path only after checking the bundle, signature, applicable admission policy, freshness, authorized primary for epoch $t$, and consistency with the authenticated state history.

Let $\mathcal{V}$ be the eligible vendor set. The primary role rotates according to an externally verifiable selection policy. Where unpredictability is required, selection needs a bias-resistant randomness source and enforceable eligibility. Because exactly one primary executes each epoch, rotation does not inherently impose synchronous cross-vendor coordination on the fast path. Vendor and configuration allowlists may be updated on vulnerability disclosures, abnormal attestations, or confirmed compromise, restricting future execution to $\mathcal{V}'\subseteq\mathcal{V}$.

Clients may restrict execution to a preferred vendor or subset. The verifier enforces these constraints. A restricted policy reduces available diversity and may preclude independent cross-vendor checks; a system must not silently weaken the client's requirements to preserve availability.

Non-primary executors or authorized auditors may re-execute a committed batch asynchronously. Given the same authenticated prior state, inputs, policy and any required deterministic randomness, a discrepancy in state or output signals disagreement. For randomized commitments, comparison requires the same commitment openings or another authorized means of comparing the underlying values. The verification policy may suspend affected finalization and require re-execution across independently admitted platforms or a validity proof to resolve the dispute. A conflict alone does not establish which executor is correct. Where operators are economically bonded, an independently enforceable adjudication mechanism may impose penalties; this is not necessary for the cryptographic guarantee.

Confidentiality constrains re-execution: plaintext must not automatically be disclosed to another executor solely because it is available. Replication is permitted only to independently admitted environments under the user's policy, or verification must rely on a proof that does not reveal the witness to the verifier. Rotation limits prolonged dependence on a vendor but does not prevent transient incorrect responses or undo disclosure of a secret.

\subsection{Platform ownership assurance}
Standard remote attestation supplies evidence of the measured identity and configuration of a TEE-enabled platform under the manufacturer's root of trust. The verifier appraises that evidence against reference values and policy, consistent with the RATS architecture \cite{rats}. Attestation does not alone establish which organization operates the hardware or whether a workload runs in an approved, physically secured deployment domain. This gap is relevant for confidential virtual machines (CVMs) and TEE threat models excluding physical attackers.

We adopt the Data Center Execution Assurance (DCEA) approach \cite{dcea}, combining manufacturer-rooted attestation with an independent, infrastructure-owner-rooted platform assertion. The manufacturer attests the measured environment; the owner attests platform membership in an approved operational domain. The assertion must be supported by trusted enrollment, inventory, and physical-security practices; ownership alone is not cryptographic proof of geography or physical protection.

Admission requires dual evidence
\begin{equation}
 E=(Q_{\mathrm{TEE}},Q_{\mathrm{PO}},n,m),
\end{equation}
where $Q_{\mathrm{TEE}}$ is manufacturer-backed attestation, $Q_{\mathrm{PO}}$ is ownership evidence asserting membership in approved domain $\mathcal{D}$, $n$ is a verifier-supplied freshness challenge, and $m$ contains identifiers and references needed to bind both bundles.

The verifier enforces (i) identity binding, ensuring both bundles refer to the same platform and admitted environment; (ii) challenge binding, ensuring evidence is produced for the requested session; and (iii) time-bounded validity and revocation. Both bundles must validate under their respective roots and refer to the same platform for the same challenge.

For CVMs, ownership evidence may be carried via a virtual Trusted Platform Module (vTPM), provided its identity and evidence are verifiably rooted in an enrolled physical platform and bound to CVM attestation. A vTPM quote alone does not establish physical chassis identity. Manufacturer-backed platform ownership endorsements, where supported, may provide a hardware-native alternative. Either is accepted only when necessary platform and domain bindings are verifiable.

POA narrows the allowed environment and makes physical-security assumptions explicit. It does not stop an attacker compromising hardware inside an approved facility, nor remove dependence on the ownership authority and its enrollment procedures.

\subsection{Zero-knowledge verification of execution}
We use ZK proofs as an independent correctness backstop for selected transitions, not as a replacement for the latency-sensitive execution path. Let $F$ be a specified deterministic transition function including execution rules. For nondeterministic workloads, committed inputs must include relevant observations, random choices, or candidate outputs unless those computations are themselves included in the proved relation.

The prover establishes $R(\mathrm{pub}_t,w_t)=1$, with public inputs
\begin{equation}
\mathrm{pub}_t=(d,t,r^I_t,r^P_t,r^S_t,r^S_{t+1},r^O_t).
\label{eq:public}
\end{equation}
The witness $w_t$ contains the data, commitment openings, and intermediate computations needed to demonstrate that
\begin{equation}
 (S_{t+1},O_t)=F(S_t,I_t,P_t),
 \label{eq:transition}
\end{equation}
that all committed values open consistently to the public inputs, and that action-specific checks included in the transition hold. The verifier additionally checks an approved verification key or program identifier bound to the policy, freshness, and continuity from the preceding verified state. The proof must bind the actual transition rules rather than merely attest a prover-supplied policy identifier. Committing to the output prevents a state-validity proof from being repurposed to authorize a different externally released action.

The witness is not published. A ZK proof can conceal witness values from the verifier, subject to leakage inherent in public inputs and outputs. Proof generation may nevertheless require private data: the prover must be operated in an authorized confidential environment, by the data owner, or through another privacy-preserving mechanism. A proof cannot restore confidentiality lost through compromised execution.

A typical lifecycle is:
\begin{enumerate}
\item \textbf{Request admission.} Clients submit authenticated requests. Sensitive inputs are released only to an executor satisfying admission policy.
\item \textbf{Attested execution.} The primary executes the specified rules and returns the commitment in Eq.~\eqref{eq:commit} and associated attestation and signature. A provisional response is available after fast-path checks.
\item \textbf{Asynchronous proving.} An authorized prover constructs $\pi_t$ for the committed transition and output under the applicable policy.
\item \textbf{Independent verification.} The verifier checks $\Verify(\pi_t,\mathrm{pub}_t)=1$, validates binding to the commitment and policy, and records a verified checkpoint extending the authenticated history.
\item \textbf{Action gating.} Irreversible or policy-critical outputs are released only when the verified checkpoint covers the relevant action and authorization.
\end{enumerate}
A client may accept a provisional result when $\AcceptTEE(t,C_t)$ holds. A finalization or action gate requires $\AcceptZK(t,C_t)$, which checks proof validity, binding, authorization and state continuity. The gate must be outside the control of a potentially compromised executor. At release, it checks that the requested action matches the proved output and remains authorized under the applicable policy. The gateway atomically records consumption of a unique action identifier bound to the proved output; external services must support idempotent execution or equivalent coordination to prevent duplicate effects across retries. A ledger contract or independently controlled verifier and action gateway can implement this interface.

If TEE trust is degraded, the system can tighten policy, suspend affected workloads, revoke keys or admitted versions, and resume from the last verified checkpoint. Provisional descendants of an invalid commitment must be discarded or recomputed. All transitions between consecutive verified checkpoints must be covered by valid proofs, whether proved individually or in a batch; skipping an unverified transition would invalidate the guarantee. If a proof cannot be produced or state continuity established, irreversible actions fail closed.

\section{Evaluation}
\subsection{Financial execution case study}
\begin{figure}[t]
\centering
\includegraphics[width=\columnwidth]{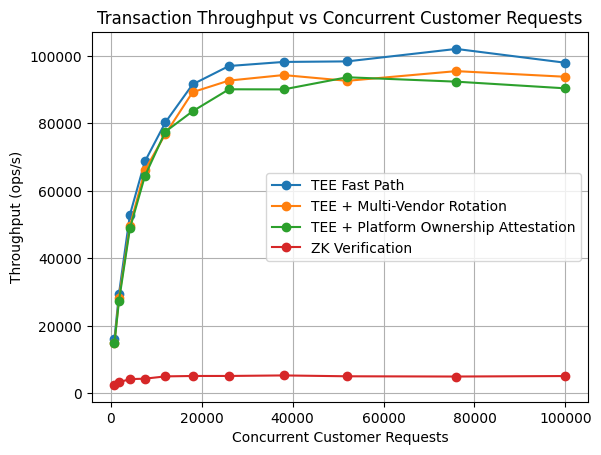}
\caption{Reported transaction throughput versus concurrent customer requests for the original financial execution workload. Curves compare the TEE fast path, multi-vendor rotation, platform ownership attestation, and ZK verification.}
\label{fig:throughput}
\end{figure}

We use the previously evaluated financial transaction-processing workload as a case study for latency-sensitive, stateful execution. Such workloads have deterministic execution rules, high concurrency, and distinguishable provisional and irreversible operations. The architecture itself does not require an exchange or settlement ledger.

Fig.~\ref{fig:throughput} presents the original results under increasing client load for four modes: (i) a TEE fast-path baseline, (ii) TEE execution with multi-vendor rotation, (iii) TEE execution with platform ownership attestation, and (iv) execution with ZK verification. The workload consists of a representative mix of exchange transactions; throughput is measured as successfully processed operations per second at the execution boundary. Each point is reported as the mean of multiple steady-state runs.

The fast path scales rapidly and reaches approximately $10^5$ operations/s. Vendor rotation and ownership assurance preserve the overall scaling behavior, with reported throughput overheads of approximately 5\% and 8\%, respectively, relative to the fast path; the plotted gaps vary with client load. ZK verification reaches substantially lower throughput, approximately $5\times10^3$ operations/s at saturation, supporting separation of immediate execution and independent verification.

These previously reported measurements are retained as workload-specific evidence. The original benchmark description does not specify hardware versions, proof configuration, batching, run count or variance; it is not directly comparable with the new authorization microbenchmark below, which uses a different workload and documented experimental protocol. Neither benchmark establishes performance on arbitrary physical edge devices.

\subsection{Stateful authorization microbenchmark}
We instantiate the independent correctness path for a synthetic resource-authorization workload motivated by an agent invoking a metered tool or a managed device consuming a resource budget. Let $b_t$ and $b_{t+1}$ be private 32-bit budget values, $a_t$ a public requested debit with $1\leq a_t\leq1000$, and $s_t,s_{t+1}$ fresh private salts. The relation checks $b_t=b_{t+1}+a_t$ and binds both states and the requested action to the same domain $d$, policy version $p$, epoch $t$, and request identifier $r_t$. Using the Poseidon hash $H$ \cite{poseidon}, the public values include
\begin{align*}
 c_t &= H(d,p,t,b_t,s_t),\\
 c_{t+1} &= H(d,p,t+1,b_{t+1},s_{t+1}),\\
 x_t &= H(d,p,t,r_t,a_t).
\end{align*}
The monitor rejects invalid amounts and underflow; an independently run verifier checks proof validity, domain, policy, epoch, action commitment and state continuity. Repeated request identifiers and a proof that does not extend the current root are rejected. This is a concrete specialization of the general relation in Section~4; the prototype does not encode AI inference, nor does it perform any real external actuation.

\paragraph{Implementation and protocol.} We implement the relation in Circom and the PLONK \cite{plonk} proof system over BN254 using snarkjs 0.7.5, circomlib 2.0.5, circomlibjs 0.1.7 and Node.js 24.24.0. The circuit has 2,711 R1CS constraints (4,136 PLONK constraints). In each of the two environments, we measure 3,000 provisional policy computations, excluding 20 warm-up operations, and 30 single-transition proof generations (including witness generation), proof verifications and gate checks, excluding one proof warm-up. The provisional computation includes state construction and the three Poseidon commitments; it excludes remote request admission, signatures, attestation and network time. Timings are sequential, measured with a monotonic clock and reported as empirical medians and 95th percentiles. The gate-timing measurement follows a direct verification of the same proof and may benefit from caching; it is not an independent cold-start comparison. Proof generation and verification are measured separately. Public proof material and raw timings are checked outside the benchmark process.

\input{results-section.tex}

\paragraph{Implications for asynchronous verification.} Let $\lambda$ be the arrival rate of operations requiring proof and $\mu$ the effective proof-service rate, including generation, verification and checkpoint dependencies, expressed in the same units. Sustainable proof-gated throughput cannot exceed $\mu$; a persistent $\lambda>\mu$ increases backlog even while provisional computation remains responsive. Practical deployments must dimension proving capacity, batch transitions, enforce a bound on unverified backlog, or apply admission backpressure. Asynchrony separates response latency from proof completion; it does not eliminate proving cost.

\section{Security Analysis}
The analysis uses claim-specific assumptions: (A1) the verifier and authenticated history correctly enforce policy, signature binding, freshness, authorization, revocation, and state continuity; (A2) an eligible, independently administered TEE stack remains uncompromised where honest cross-vendor recomputation is required; (A3) the ownership authority, enrollment process, and platform binding correctly and unforgeably represent approved-domain membership; and (A4) the proof system is sound, the circuit faithfully represents the specified policy, and public inputs bind to the authorized action. Claims about external effects additionally assume the effect is mediated exclusively by an independently enforced action gate.

\subsection{Vendor compromise}
Suppose an attacker compromises the TEE stack of vendor $v^\star\in\mathcal{V}$, allowing manipulation of enclave outputs or execution signing keys.

\medskip\noindent\textbf{Claim 1 (Conditional temporal containment and detectability).}
Assume (A1)--(A2), an externally enforced primary-selection policy, honest re-execution of relevant committed transitions, and dissemination of conflicting evidence to an independent verifier. Compromise of one vendor is insufficient to make an incorrect transition pass honest cross-vendor recomputation of the same inputs and policy. A compromised vendor cannot act as primary in epochs where it is not authorized. For proof-gated irreversible actions, Claim~3 applies.

\smallskip\noindent\emph{Argument.}
If $v^\star$ is authorized for epoch $t$, it may produce a malicious commitment $C'_t\ne C_t$ that passes fast-path admission. If an honest independent executor obtains the same committed inputs, prior state, policy and required randomness, it computes the correct state and output. A disagreement in outputs or commitments recomputed using the same openings permits suspension of affected finalization and resolution.

If $v^\star$ is not authorized to act as primary, the verifier rejects its purported primary commitment. With an enforceable rotation policy, exposure to the compromised vendor is constrained by that policy. Monitoring and revocation can reduce future exposure.

Rotation alone does not ensure detection within a bounded period: an operator may withhold inputs, censor evidence, or prevent re-execution. Detection depends on independent access to data and an available challenge channel. Rotation also does not prevent disclosure from a compromised epoch. We do not infer an unconditional probability of integrity failure or privacy guarantee from diversity alone.

\subsection{Physical deployment risk}
Physical compromise can undermine hardware trust, expose secrets, or permit execution manipulation. POA addresses admissibility rather than attempting to defeat all physical attacks.

\medskip\noindent\textbf{Claim 2 (Admission constrained to approved domains).}
Assume (A1) and (A3), including a fresh, non-transferable cryptographic binding of both evidence bundles to the same platform. A platform outside approved domain $\mathcal{D}$ cannot produce admissible execution evidence under configured policy, except by violating assumed evidence integrity or binding.

\smallskip\noindent\emph{Argument.}
Admission requires $Q_{\mathrm{PO}}$ to verify under an approved root, assert current membership in $\mathcal{D}$, and bind to the same fresh challenge and platform as $Q_{\mathrm{TEE}}$. Under (A3), a non-member cannot obtain a valid membership assertion. Under (A1), stale, cross-platform, or improperly bound assertions cannot satisfy admission.

The conclusion is relative to the meaning and correctness of the membership assertion; it is not independent proof of geography or that an authorized facility cannot be compromised. If the authority is dishonest or mis-enrolls hardware, the claim's assumptions fail.

\subsection{Correctness under TEE compromise}
Consider an attacker able to manipulate fast-path outputs and generate evidence sufficient to satisfy $\AcceptTEE$, even following compromise of multiple TEE vendors.

\medskip\noindent\textbf{Claim 3 (Correctness of proof-gated finalization).}
Assume (A1) and (A4), correct initial state and authorization, and an independently enforced gate releasing irreversible actions only when $\AcceptZK(t,C_t)$ holds. An adversary controlling the TEE path cannot cause that gate to accept an invalid state transition or unauthorized output relative to the encoded relation and committed inputs, except within the proof system's soundness error and the security of the binding commitments.

\smallskip\noindent\emph{Argument.}
The gate accepts only if the verifier establishes validity of $\pi_t$ over Eq.~\eqref{eq:public}, checks the approved relation, and extends the unique verified state. Starting from the trusted initial state $S_0$, induction over accepted checkpoints establishes that each verified state is reachable through transitions satisfying Eq.~\eqref{eq:transition} and the encoded constraints. The induction step follows by proof soundness, commitment binding, and the requirement that the new pre-state commitment equal the current verified post-state commitment. The gate independently checks the action against the resulting proved output commitment and consumes its unique identifier. An invalid transition, substituted output or replay therefore requires a false accepting proof, a break of commitment binding, or failure of the trusted verification or gate assumptions. This establishes integrity of the verified history, not of the provisional history.

The claim does not guarantee inputs are complete, timely, correctly sourced, or fairly ordered unless explicitly enforced in the relation and supporting protocol. A valid proof cannot guarantee an AI-generated action is semantically correct or appropriate in every physical situation. It guarantees only the formally specified relation. If a compromised executor has a separate, unmediated channel to perform irreversible actions, the gate's guarantee does not apply.

\subsection{Confidentiality and residual risks}
Hardware isolation, authenticated confidential channels, approved deployment domains, and witness-hiding proofs are complementary mechanisms for limiting plaintext exposure. Confidentiality remains conditional on the security of every component entrusted with plaintext, appropriate key management, and application-level disclosure controls. An attacker compromising an authorized environment may learn its secrets; neither subsequent proof verification nor rotating away from the vendor reverses disclosure.

Residual risks include correlated vulnerabilities, compromised enrollment or verification authorities, incorrect policies and proof circuits, side channels, traffic-analysis leakage, missing inputs, and denial of service. The architecture provides layered, scoped assurance, not unconditional trustlessness or general-purpose guarantees of AI safety.

\section{Conclusion}
We presented a defense-in-depth architecture for private and verifiable execution on managed edge infrastructure. It combines temporal multi-vendor diversity and asynchronous accountability, platform ownership assurance to restrict admitted execution domains, and ZK validity proofs as an independent correctness backstop. Separating immediate attested execution from proof-gated finalization preserves a low-latency path while enabling selected irreversible actions to be subject to independently verifiable policies.

The original financial-workload measurements illustrate throughput trade-offs across execution modes. The additional resource-authorization prototype demonstrates the timing trade-off between provisional computation and proof generation, proof validation, concurrent-processing saturation, and bounded admission under overload. The TDX measurements are bound to a verified hardware quote. These development-only experiments do not evaluate every architectural mechanism. The architecture also provides a basis for verifiable AI agents, in which sensitive context is protected within an admitted environment and explicitly specified action constraints can be independently checked. Future work should measure end-to-end latency, proof lag and resource overhead across heterogeneous edge deployments, and evaluate representative AI workloads. The guarantees depend on the stated trust, correctness and enforcement assumptions.

\end{document}

%% file: results-section.tex
\paragraph{Environments and limitations.} We use an ordinary Linux VM with an AMD EPYC 9V74 processor (restricted to two logical CPUs by affinity) and a Phala Cloud Intel TDX confidential VM (two vCPUs, 4 GB RAM, dstack 0.6.7, non-development image). Both use identical circuit and witness-generator binaries. The environments differ in hardware and memory; the ordinary VM is a reference workload, not a matched non-confidential control. The public ceremony parameters were unavailable from two download endpoints during the run, so both experiments used separately generated development-only PLONK setup parameters. The results characterize implementation behavior, not the security of a production setup.

\begin{table}[t]
\centering
\caption{Single-transition stage latency (median / 95th percentile). Values are in milliseconds unless specified.}
\label{tab:latency}
\small
\setlength{\tabcolsep}{3.5pt}
\begin{tabular}{lrr}
\toprule
Stage & Ordinary VM & Intel TDX \\
\midrule
Provisional computation & 0.408 / 0.648 & 0.618 / 0.681 \\
Proof generation (s) & 7.195 / 7.838 & 14.187 / 15.005 \\
Proof verification & 21.08 / 32.35 & 29.46 / 46.78 \\
Gate incl. verification & 13.23 / 22.72 & 28.20 / 41.61 \\
\bottomrule
\end{tabular}
\end{table}

\paragraph{Latency and proof validity.} Table~\ref{tab:latency} shows that provisional policy computation is sub-millisecond at the median in both environments, whereas single-transition proofs take seconds. Peak process resident memory was 387 MiB and 281 MiB respectively. All 60 recorded proofs were verified in a separate process against their supplied verification keys; that verifier also checked state continuity from the reported initial commitment. Each environment passed all 11 selected negative cases, including replay, altered public context and inconsistent state transitions. Independently mutating each of the eight public inputs and one proof evaluation for every recorded proof yielded 540 rejected mutations in total. Direct circuit witness and constraint tests on the ordinary VM accepted all four valid boundary cases and rejected all eight invalid cases, including field-wrap underflow, out-of-range budgets and epoch overflow. These are targeted regression checks, not a proof of circuit soundness.

\paragraph{Remote attestation.} In the TDX VM, the report data binds a 32-byte externally generated challenge and the SHA-256 digest of the exact measurement file. Ten local quote requests had a median of 13.74 ms and empirical 95th percentile of 25.36 ms; these exclude remote appraisal. We independently verified the final Intel DCAP quote with signed collateral using DCAP-QVL, recording an \texttt{UpToDate} TCB status and no advisories at verification time. Its report data matched the challenge and data digest. We recomputed the twelve RTMR3 runtime event digests and their SHA-384 extension chain, matched the application-compose hash to provider deployment metadata, matched the deployed Docker Compose bytes to our original manifest, and confirmed the quote had debugging disabled. Four targeted tampering tests rejected a modified quote, results file, challenge and compose event. This is evidence of execution in a measured TDX environment; it is not an independent reconstruction of all boot measurements, an independently derived application-compose serialization, or a demonstration of platform ownership assurance.

\paragraph{Bounded asynchronous verification.} A separate ordinary-VM experiment used an in-memory coordinator and a sequential proving worker. In one burst of twelve offered requests at 250 ms intervals with a four-request pending cap (including the in-flight request), four were admitted and eight received backpressure; all four admitted transitions finalized in order, with their proofs independently verified. The pending count never exceeded four. Provisional computation took a median of 1.10 ms among admitted requests, while finalization latency from arrival ranged from 8.93 to 29.33 s. This shows backpressure in a deliberately overloaded single burst, not a sustainable-throughput or recovery benchmark.

\input{concurrency-section.tex}

\paragraph{Scope and reproducibility.} The experimental artifact contains the circuit, pinned dependencies, measurement harness, raw public signals and proofs, timing samples, and verification scripts; the underlying signed attestation evidence can be inspected separately. The prototype does not implement end-to-end attested request admission, independently establish the initial state anchor, measure on physical edge endpoints, or exercise multi-vendor rotation, ownership assurance, durable recovery, or actual external effects. The results support the separation of provisional computation and independently verified authorization for this policy, not the performance or security of the architecture as a whole.

%% file: concurrency-section.tex
\begin{figure}[t]
\centering
\includegraphics[width=\columnwidth]{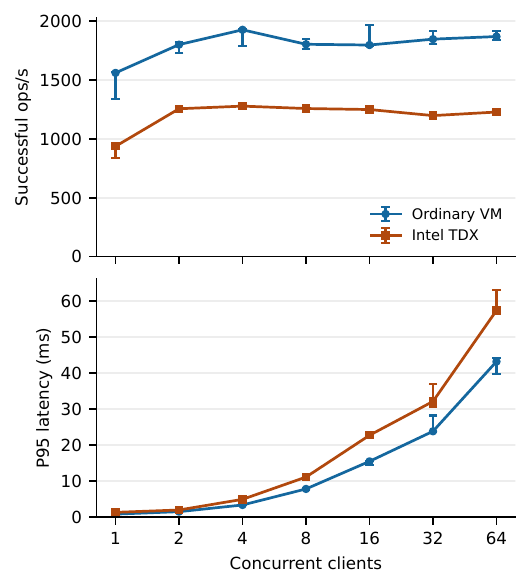}
\caption{New provisional policy-computation workload: successful operations/s and P95 client latency versus concurrent clients on ordinary and confidential VMs. Points show the median of three trials; error bars span trial minima and maxima.}
\label{fig:measured-concurrency}
\end{figure}
\paragraph{Concurrent authorization workload.} We additionally measure the same three-commitment policy computation through a single HTTP/1.1 loopback server and a separate load-generator process. Each client owns an independent resource-state stream and issues one outstanding request at a time; the client checks the response sequence and continuity of commitments. This setup tests provisional processing only, not per-request attestation, proof generation, shared-state contention, or external effects. For each of seven client counts (1, 2, 4, 8, 16, 32, 64), we run three trials in predetermined varying order: one second of warm-up followed by four seconds of measured requests (plus in-flight completion). We count successful responses, cross-check server and client counts, and record client-side round-trip latency in microseconds.

Fig.~\ref{fig:measured-concurrency} shows the measured scaling and latency trade-off. The ordinary and TDX VMs completed 151\,041 and 101\,114 measured operations, respectively, with no response failures. The highest median throughput across tested client counts was 1\,928 ops/s at 4 clients for the ordinary VM and 1\,279 ops/s at 4 clients for TDX. Median trial P95 latency at one and 64 clients was 0.88 and 43.20 ms on the ordinary VM, and 1.37 and 57.38 ms on TDX. The results characterize saturation and queuing for this particular server implementation; the hardware configurations are unmatched and the workload differs from Fig.~\ref{fig:throughput}.\par
The confidential-run measurement artifact was separately bound to a fresh challenge in an independently verified TDX DCAP quote (\texttt{UpToDate}, no reported advisories); the RTMR3 event chain and deployment manifest were checked as above.